\documentclass[12pt]{article}
\usepackage[utf8]{inputenc}
\usepackage{amsfonts}
\usepackage[margin=1in]{geometry}
\usepackage{hyperref,url,amsthm,enumerate,enumitem,
            imakeidx, xparse, mathtools,
            xcolor, color, colortbl, 
            amssymb, tensor, soul, graphicx ,titlesec,  appendix, tikz, amsmath,scalerel, comment, float, multirow, multicol, caption, subcaption, braket}
            \usepackage[authoryear,round]{natbib}
\usepackage{csquotes}
\usepackage[most]{tcolorbox}
\usepackage[nottoc]{tocbibind}
\numberwithin{equation}{section}
\usepackage{stackengine}
\usetikzlibrary{arrows,decorations.markings}
\usetikzlibrary{shapes.misc}
\usepackage{parskip}
\usetikzlibrary{arrows.meta}
\usetikzlibrary{angles,quotes}
\usepackage{tkz-euclide}
\usetikzlibrary{intersections}
\usetikzlibrary{calc}
\usetikzlibrary{backgrounds}
 \usetikzlibrary{positioning,decorations.pathreplacing}

\usepackage{parskip}
\hypersetup{
pdfstartview = {FitH},
}
\hypersetup{
	colorlinks=true,         
	linkcolor=brown,          
	citecolor=blue,        
	urlcolor=blue            
}

\definecolor{burgundy}{RGB}{125,32,82}
\definecolor{finalred}{RGB}{180,35,35}
\definecolor{effgreen}{RGB}{45,125,70}
\definecolor{stblue}{RGB}{43,91,170}
\definecolor{gold}{RGB}{180,125,20}

\newcommand{\be}{\begin{equation}}
\newcommand{\ee}{\end{equation}}

\definecolor{darkblue}{rgb}{0.0, 0.0, 0.65}
\definecolor{darkred}{rgb}{0.65, 0.0, 0.0}
\definecolor{darkgreen}{rgb}{0.0, 0.65, 0.0}

\definecolor{carblue}{rgb}{0.6, 0.0, 0.85}
\definecolor{carred}{rgb}{0.85, 0.6, 0.0}
\definecolor{cargreen}{rgb}{0.0, 0.85, 0.6}

\definecolor{darkblue'}{rgb}{0.25, 0.25, 0.85}
\definecolor{darkred'}{rgb}{0.85, 0.25, 0.25}
\definecolor{darkgreen'}{rgb}{0.25, 0.85, 0.25}

\definecolor{carblue'}{rgb}{0.75, 0.35, 0.95}
\definecolor{carred'}{rgb}{0.95, 0.75, 0.35}
\definecolor{cargreen'}{rgb}{0.35, 0.95, 0.75}

\definecolor{darkorange}{rgb}{1.0, 0.5, 0.0}
\definecolor{darkbrown}{rgb}{0.6, 0.3, 0.0}
\definecolor{cargreen}{rgb}{0.0, 0.8, 0.6}
\definecolor{darkpink}{rgb}{0.9, 0.3, 0.5}
\definecolor{gold}{rgb}{0.85, 0.65, 0.1}
\definecolor{bluette}{rgb}{0.3, 0.25, 0.55}

\usepackage{authblk}

\makeatletter
\renewenvironment{abstract}{%
    \if@twocolumn
      \section*{\abstractname}%
    \else 
      \begin{center}%
        {\bfseries\sffamily\abstractname\vspace{\z@}}
      \end{center}%
      \quotation
    \fi}
    {\if@twocolumn\else\endquotation\fi}
\makeatother

\title{Epistemic Risk and Realism About String Theory}
\date{}

\begin{document}

\author[1]{\sffamily    Richard Dawid   \thanks{ richard.dawid@philosophy.su.se  }}
\author[2]{\sffamily Roukaya Dekhil \thanks{roukaya.dekhil@philosophy.su.se }}

\affil[1]{\small Stockholm University, Stockholm, Sweden}
\affil[2]{\small Stockholm University and Nordita, Stockholm, Sweden}
\maketitle
\begin{abstract}


Scientific realism about string theory faces the problem that string dualities make it difficult to understand how ontic commitment can be associated with a realist view. In a recent paper, it was suggested to decouple realism about string theory from any endorsement of a particular ontology. To give substance to such a form of realism, one needs to spell out how realism still differs from empiricism. The present paper offers an answer to this question. 
We argue that realism about string theory is best understood in terms of epistemic risk, thereby relying on an idea that has been proposed in the context of effective realism. 
\end{abstract}


\section{Introduction}
Dualities in contemporary high-energy theory have challenged and reshaped the realism debate in a revolutionary manner (\cite{Dawid2007, Rickles2011, Matsubara2013, Bihan}). In string theory, empirically equivalent descriptions may differ strikingly in their spacetime interpretation, their basic variables, and even in what they take to be fundamental\footnote{\cite{Witten_1995, Maldacena:2024qlf, Polchinski:1998rr}}. T-duality exchanges large and small radii, S-duality exchanges weak and strong coupling, whereas AdS/CFT relates a gravitational bulk theory to a non-gravitational boundary theory. The standard realist strategy of reading off ontology directly from a single preferred formulation is therefore no longer available. Recent work by \cite{Dawid:2025knu} accounts for this situation by separating realism from ontology. On their proposal, the ontology is tied to an observer's perspective and, thereby, to the theory's ground state the observer finds themselves in. The ontology represents the dual description based on which the ground state the observer finds themselves in sits in a near-classical limit. Realist commitment, to the contrary, is directed toward the full theory. Realism is about the commitment to the theory’s (approximate) truth, meaning that spelling out the real theory does not start from what is observed but merely needs to explain it. Within this understanding of realism, one neither selects one dual nor reduces to a common core (see for instance \cite{DeHaro:2025gby, RICKLES201762, Matsubara2018, HUGGETT201781}). Rather, one takes the full theory, as specified by the entire set of dual descriptions as the basis for realist commitment, without insisting on any real ontology.

The described decoupling of realist commitment from ontology raises one important question, however: if realist commitment is not based on the endorsement of an ontology, what is it that distinguishes scientific realism from empiricism? In this paper we will offer an answer to this question that proceeds along the lines of the analysis of effective realism carried out in \cite{DawidStoeltzner2026}. Connecting the concepts of scientific realism in effective gauge theories (see \cite{ williams_efectiverealism, Fraser2018-FRATRG}) and in quantum gravity (\cite{Dawid:2025knu, crowther2017intertheoryrelationsquantumgravity, Crowther:2016hhh}), we will provide a coherent overall understanding of the role of realist commitment in high-energy physics. It will turn out that the issue of scientific realism, understood along those lines, becomes closely associated with deep physical questions that arise in the given context.

The remainder of this paper is organized as follows. Section \ref{sec:1} introduces the idea to separate realism from ontology (\ref{sec:1.1}) and presents the position of effective realism (\ref{sec2:2}). Section \ref{sec:3.1} develops the concept of epistemic risk as the central criterion for distinguishing different forms of realist commitment and applies this framework to string theory in particular. In Section \ref{sec:3.2}, we examine the case in which string theory is interpreted as a final theory, arguing that this corresponds to a maximal form of epistemic risk. We then turn our focus in Section \ref{sec:3.3} to the more challenging case in which string theory is not expected to be a final theory, exploring whether effective realism can be meaningfully formulated in the absence of a clearly identifiable domain of applicability and discussing the implications of this perspective for dualities and realist commitment. Finally, Section \ref{conclusion} summarizes the main results and reflects on the significance of effective realism as a philosophical framework for interpreting contemporary fundamental physics.

\section{The status of ontology and effective realism}
\label{sec:1}

\subsection{Decoupling realism from ontology in string theory} 
\label{sec:1.1}
Dualities in string theory pose a distinctive challenge for realist commitment in scientific theories.  Exact dualities relate physical descriptions that differ significantly in their ontological content, while remaining empirically equivalent.  For instance, T-duality in string theory exchanges momentum and winding modes, where it relates a string theory with a given radius $R$ in a compactified dimension to a different string theory with radius $\alpha'/R$, $\alpha'$ being the Regge slope parameter (see \cite{Green:1987sp,Polchinski:1998rq,Polchinski:1998rr}).
Another duality is that of AdS/CFT, relating a gravitational theory in a higher-dimensional spacetime to a non-gravitational quantum field theory defined on its boundary (see \cite{Maldacena:2024qlf}). Dualities in this case highlight a tension between the realist commitment of a theory and its ontology (see \cite{Dawid_2013, Rickles:2014fha, Huggett2020-WTHBST}).

An influential response to this challenge was proposed by the common core approach to duality (see for instance \cite{DeHaro:2025gby, RICKLES201762, Matsubara2018, HUGGETT201781}). According to this strategy, realism should be linked to the underlying structure that remains invariant across the dual descriptions. The ontological and realist commitments of the theory are therefore identified with the common core obtained by removing those elements of the dual models (theories), which are not preserved by the duality transformation (the isometry relations between state space and those between sets of physical quantities).  

\cite{Dawid:2025knu} argue that the challenge raised by dualities in the context of string theory and quantum mechanics points towards a radically different conclusion from the common core approach. They propose to decouple realism from ontological commitment. They argue that \textit{in many important cases, the common core provides no basis for spelling out the empirical
import of a scientific theory.} In particular, the structures that differ across dual descriptions are not arbitrary representational features but are precisely those that provide access to the physical world through specific empirical regimes. In string theory, the distinct spacetime pictures associated with different perturbative descriptions arise in particular near-classical limits of the theory\footnote{ For the relation between string dualities and distinct classical or near-classical limits  we refer to \cite{10.1093/oso/9780198831501.003.0012}. On the failure of familiar spacetime structures to remain invariant across dual descriptions, see \cite{Bihan, HUGGETT201781, DeHaro_2020}. Huggett’s analysis of T-duality is particularly relevant here: the dual descriptions disagree about target-space radius while remaining observationally equivalent, motivating a distinction between target space and the higher-level spacetime that is phenomenologically accessible. The interpretation of such empirically accessible structures as the appropriate locus of ontological commitment is developed explicitly by \cite{Dawid:2025knu}. }. These structures are indispensable for connecting the theory to observation, yet they are not preserved across the duality map. On this view, ontology is not what the theory most fundamentally says exists; it is what becomes available when the theory can be connected to measurement, localization, and phenomenology. 

Ontology thus should not be associated with the common core. Nor should dualities be taken to point at an underdetermination of ontology. Rather, ontology should be assigned a role that is decoupled from realist commitment. 
From this lens and drawing on Dennett's notion of a compression algorithm \cite{Dennett1991-DENRP}, Dawid and Franzmann argue that a scientific theory earns realist commitment insofar as it successfully compresses and organizes empirical information, generating explanatory and predictive power. Ontology serves a different function. It is not associated with the theory as a whole but with those structures that emerge in empirically accessible regimes, such as subsystem decompositions in quantum mechanics or perturbative spacetime descriptions in string theory. It provides a way of representing the world from the perspective available to observers. That perspective, however, is determined by the theory's ground state in which the observer finds themselves. Since that ground state is dynamically selected based on the full theory, and since realist commitment is about the (approximate) truth of the full theory, realist commitment does not amount to endorsing any ontology. Realism, in this view, is concerned with the truth of the underlying full theory itself, while ontology remains a context-dependent feature of particular near-classical regimes. Dualities make this distinction important by establishing that different ontologies can arise from the same theory without affecting what realism is ultimately about.
They advance the notion of observer-based ontologies, meaning  \textit{ontologies that are contingent and tied to specific representational structures, like subsystem decompositions in quantum mechanics or near-classical limits in string theory, but do not carry over to the level of fundamental description.}

To understand the separation between realism and ontology, Dawid and Franzmann situate string theory at the top of a tower of effective theories running from low-energy physics up to the string scale. At low energies, the Standard Model\footnote{For the empirical status of the Standard Model itself see \cite{bechtle2022bottomsupstandardmodel}.} provides an effective description of one possible ground state of string theory, assuming a four-dimensional spacetime with the familiar features required for localization, measurement, and near-classical physics. Moving upward, this description is expected to be embedded in higher-energy effective theories, such as supergravity theories, and ultimately in string theory or M-theory\footnote{For philosophical discussions of the relation between effective low-energy descriptions and more fundamental physics, including the emergence of spacetime and the role of effective field theory in connecting different theoretical levels, see \cite{Crowther:2016hhh, crowther2017intertheoryrelationsquantumgravity}. For the effective-theory hierarchy from string compactifications to low-energy particle physics, see \cite{douglas_compactification}. On the relation between supergravity, string theory and M-theory see \cite{Witten_1995, Maldacena_1999, Polchinski:1998rr, Denef:2008wq}.}. In this picture, the role of ontology can be clarified as follows.  Ontological commitment becomes wedded to realist commitment only at levels where a theory has a determinate domain of applicability and empirical access is possible. In the case of T-dual string theories, the spatial interpretation is fixed by asking which parameter connects to the spatial parameter of the low-energy effective theory. If one compact dimension is large compared to the string length, it is this large dimension (not its T-dual counterpart) that links up with the spatial dimension of the effective low-energy description. The ontology of space, therefore, belongs to the near-classical limit that grounds the corresponding effective theory.  

Different dual models thus identify different near-classical limits of string theory through their perturbative expansions. Each such limit \textit{anchors a tower of effective theories} in which dualities and supersymmetries are broken, eventually leading to a low-energy description with a definite ontology. The ontologies associated with dual descriptions are therefore linked to \textit{effective} ontologies at energy levels where, since dualities are broken, one ontology can be identified with the effective theory. That effective ontology can then indeed be associated with realist commitment. Only at the fundamental level where dualities are present, do realism and ontology decouple. 

Once realism is detached from ontology at the fundamental level, a new important question arises: If realism is no longer grounded in ontology, then what does realist commitment amount to? 

 As we will explain in Section \ref{sec2:2}, a similar problem appears already in the context of realist commitment to effective theories. There, \cite{DawidStoeltzner2026} propose a solution based on epistemic risk and a nuanced understanding of universal claims. In the following section, we will link the two contexts to develop an overall perspective on realist commitment in high-energy physics.


\subsection{Effective realism}
\label{sec2:2}
Fundamental realism claims that the given theory is to some extent and in some specific way similar to the true theory (see \cite{Psillos2005-PSISRH-5, Chakravartty2007-CHAAMF-2}). 
As a consequence, to give a conclusive verdict about the legitimacy of realism, one would require at least some knowledge of the true theory to begin with. 
Effective realism (\cite{williams_efectiverealism, Fraser2018-FRATRG}) by contrast, maintains that the theory one is realist about is a viable effective theory of the true theory. Nothing substantive about the fundamental theory needs to be assumed in order to justify effective realist commitment. 

The contrast with fundamental realism becomes very clear in the case of the Standard Model.
A fundamental realist about the Standard Model would need to argue that the Standard Model already establishes something about physics at the fundamental Planck scale theory of which the Standard Model is an effective theory. Yet critics of this position emphasize that nothing in the Standard Model  necessarily survives into quantum gravity, and therefore no direct realist inference can be justified\footnote{\label{footnote:Rue_lady_Loren}For the difficulty of inferring fundamental ontology from the successful structures of effective quantum field theories, see \cite{article}, who questions whether renormalization-group stability warrants claims about what survives in a future fundamental theory, and  \cite{LadymanForthcoming-LADEOS}, who supplement effective realism with ontic structural realism. On possible radical ontological discontinuity at the quantum gravity scale, particularly through emergent spacetime, see  \cite{Crowther:2016hhh}, \cite{HuggettWuthrich2013}, and \cite{DawidStoeltzner2026}.}. The effective realist allows for realist commitment nevertheless by severing the connection between realist commitment and the true fundamental theory. On their account, realism about an effective theory should just amount to the statement that the theory is empirically fully adequate within a restricted domain, its domain of viability. The effective realist therefore remains agnostic about the nature of the underlying fundamental ontology. This, in turn, allows for the possibility that the true theory may differ radically from the ontology of the effective theory.
 
 While such a position looks better suited to the way physicists think about effective theories, the question is whether it qualifies as a realist view. Authors such as Ruetsche, and Ladyman and Lorenzetti (see footnote \ref{footnote:Rue_lady_Loren})
 argue that a view that allows the true fundamental ontology to be entirely different from the ontology of the effective theory could not be distinguished from empiricism. They hold that the scientific realist about an effective theory needs to spell out some ontic commitment that specifies those aspects of the effective theory that survive at the level of the true fundamental theory.

 \cite{DawidStoeltzner2026} propose an understanding of realist commitment that does render effective realism a genuine form of scientific realism. Scientific realism, on this account, should be primarily understood in terms of taking the epistemic risk associated with endorsing a universal claim with regard to a given theory's viability.


Empiricism can be distinguished from scientific realism because it refrains from endorsing any universal claim about the epistemic status of a scientific theory. An empiricist may, in many cases, expect specific predictions made by well-confirmed scientific theories to be correct. However, the empiricist remains fully open to the possibility that current theories will need to be amended in any imaginable way in light of future data. Therefore, the empiricist will not take the step from having credence in individual experimental outcomes to having high credences in universal statements about a theory's status\footnote{For constructive empiricism and the distinction between accepting a theory as empirically adequate and endorsing it as true see \cite{VanFraassenBas1980-VANTSI, vanFraassen2004-VANTES-19, ladymann_emp, Fraassen2009-FRATPO-76, Dicken2010}.}. 

According to \cite{DawidStoeltzner2026}, the step towards endorsing universal claims about a theory's status is the defining criterion of scientific realism. The crucial question for understanding a specific form of scientific realism is not which ontology is being endorsed, but rather what \textit{kind} and what \textit{degree} of epistemic risk the given realist is willing to take. 
Fundamental realists and effective realists take epistemic risk in different ways.
 
The fundamental realist maintains that a given scientific theory is similar to the true theory in some specified respect, ontologically, structurally, causally, or otherwise. Thereby, they take the epistemic risk to assert the survival of the specified ontic commitment all the way to the true theory. Their epistemic risk is limited, however, by allowing for empirically relevant differences between the theory they are realist about and the true theory, as long as those differences do not threaten the ontic claims about the theory on which their realism is based.

The effective realist claims that the effective theory in question is fully empirically adequate within a specified domain of applicability. Therefore, the epistemic risk they are willing to take is reduced compared to fundamental realism in one respect, as they limit the domain within which their realist commitment plays out.
But the epistemic risk taken is increased compared to fundamental realism in another respect as, unlike the fundamental realist, they claim the theory's full empirical viability within the specified limited domain. 

It is important to note that, due to the described complexity of epistemic risk-taking patterns, there is no clear sense in which one of the two forms of scientific realism carries greater epistemic risk than the other. The situation is represented schematically in Figure~\ref{fig:realism-cube}.a.

The described distinction between different patterns of epistemic risk will provide the basis for examining what realist commitment can amount to in the case of string theory.

\section{Epistemic risk in string theory}
\label{sec:3}

\subsection{Setting the stage}
\label{sec:3.1}


The epistemic risk-based account of scientific realism, as developed in \cite{DawidStoeltzner2026} in the context of effective realism, provides a framework for understanding realist commitment without relying on an ontology.  
The epistemic risk associated with endorsing a universal claim regarding a theory's status does not need to be linked to ontological claims. It can also be associated with claims of empirical adequacy. Epistemic risk-based realism can therefore, in principle, be extended to the context of string theory, where realism has been proposed to be detached from ontology, as we discussed in Section \ref{sec:1.1}. Being a realist about string theory on that account does not amount to endorsing a specific ontology but to endorsing some universal statement about the viability of string theory. 

The question then becomes: which kind of universal statement does the realist about string theory endorse? We recall that the effective realist asserts the full empirical adequacy of the effective theory within its empirically established domain. However, this response is not available to the string theorist in a straightforward way because string theory is not understood to be an effective theory in a canonical sense. String theory introduces a minimal length scale\footnote{For an early analysis of the short-distance behavior of string theory beyond the Planck scale, which motivates the idea of a stringy minimal length, see \cite{Gross:1987ar}.}, which implies that the theory's own conceptual framework blocks the possibility of understanding it as an effective theory, as a matter of principle. 
So what kind of universal statement can the string theorist endorse instead?

Before tackling the question directly, it is helpful to return to the comparison of effective and fundamental realism made in Section \ref{sec2:2}. 
Empiricism takes the least epistemic risk by refraining from any universal claim regarding the status of a given scientific theory. 
Effective realism adds epistemic risk by stating that the endorsed theory will always remain empirically adequate within its empirically established domain. Fundamental realism merely asserts the theory's approximate truth but does not limit its universal claim of approximate truth to a domain of applicability. 
In some respect, the effective realist thus takes a higher epistemic risk than the fundamental realist: while the fundamental realist only asserts the approximate truth of the endorsed theory - which is compatible with the occurrence of empirical anomalies - the effective realist asserts the theory's full empirical adequacy within its empirically established domain. 

Let us now consider the following question: what happens if one combines the epistemic risks taken by both the fundamental and the effective realist? This would amount to asserting full empirical adequacy without qualifying this statement by introducing a domain of viability. Views of this kind have been expressed with respect to string theory. They amount to a final theory claim in the sense that no empirical data can ever be collected that would disagree with the theory's predictions and therefore establish the need for a different theory. This transition is represented in Figure~\ref{fig:realism-cube}.a: final theory realism extends the effective realist commitment by adding the claim that the theory will not be superseded by a more fundamental framework. It can also be viewed, however, as strengthening the claim made by fundamental realism to assert full empirical viability.

\subsection{The final theory reading of string theory}
\label{sec:3.2}
String theory, understood as a final theory, is not merely taken to be empirically adequate within a circumscribed domain, nor merely regarded as an effective description awaiting a more fundamental successor. Rather, it is elevated to the status of the ultimate framework of physical reality. Realism, then, endorsing the final theory perspective, projects the stability of the theory across all possible future theoretical inquiry. One is not merely committing to the stability of string theory in light of future empirical discoveries; one is committing to the claim that no future theoretical framework will supersede it as a more fundamental description of nature. Consequently, the final theory realist assumes responsibility not only for the empirical success of the theory but also for its finality.
In simpler terms, a final theory realist perceives future development in string theory as a reformulation, further illumination or better explication of the theory but does not expect it to reveal string theory as merely an approximation to a deeper, more fundamental framework.  What is at stake in this sense is no longer the persistence of string theory within a domain, but its persistence as the ultimate horizon of fundamental physics.

Final theory claims with respect to string theory have been considered and suggested by physicists (\cite{weinberg_finality, Witten1996, GREEN}). In \cite{Dawid2013-DAWTAA-2, Dawid2020-DAWCIF}, it has been argued that final theory claims do find significant, though of course inconclusive, support in a string theoretical context. In this paper, the physical case for final theory claims will not be discussed or assessed. Our discussion is limited to the question of how, if endorsed, a final theory claim is related to realist commitment.

Once applied to a final theory claim, realist commitment is no longer confined to a local domain of applicability, as is the case for ordinary effective theories, but instead becomes \textit{global} in scope. The epistemic risk undertaken by the realist correspondingly undergoes a substantial shift. What is at stake is not merely the empirical viability of the theory within a bounded domain, but the full empirical adequacy of the theoretical framework.
Integrating the described situation into the typology of realist commitment presented in Section \ref{sec:3.1}, the following three points can be made: 

\begin{enumerate}[label=\roman*)]
\item On the presented understanding of scientific realism as a declaration of taking the epistemic risk of endorsing a universal claim with regard to a theory's viability, final theory claims emerge as a conceptual step towards increasing the range of the endorsed universal claim. 
\item Endorsing a final theory claim thereby amounts to a strong form of realist commitment. 
\item  In light of the fact that the commitment to the viability of an effective theory within a specified domain already amounts to a universal claim, a final theory claim represents a gradual increase of epistemic risk compared to the endorsement of an effective theory rather than a qualitatively different type of assertion.
\end{enumerate}

The above analysis shows that a final theory perspective fits nicely into the overall typology of forms of realist commitments. As represented in Figure~\ref{fig:realism-cube}.b, the final theory view on string theory combines the types of epistemic risk taken by effective and fundamental realists and thereby amounts to the maximal epistemic risk that can be taken. Since already the epistemic risk taken by the effective realist has detached realist commitment from endorsing an ontology, the final theory realist has no problem spelling out their position without endorsing a specific ontology. What they do endorse is the full empirical viability of the theory.  

\subsection{Being a realist about string theory without endorsing a final theory claim}
\label{sec:3.3}

It seems clear that endorsing a final theory claim is not the only way to endorse the physical viability of string theory. One might be convinced of the viability of string theory without asserting that it is the last word about the fundamental laws of nature.

Is there a way to be a realist about string theory in line with this more moderate understanding of the theory's status?



Finding that route towards an account of realism about string theory is considerably more thorny. Suppose we reject the final-theory claim. 
According to the typology of realist commitment provided in Section \ref{sec:3.1}, we have only two ways to go. Either we aim for a more modest form of fundamental realism, or we aim for some kind of effective realism. At first glance, the first choice would look more natural, given that string theory has been introduced as a fundamental theory. Therefore, even if one refrains from declaring it a final theory, one might expect to be a fundamental realist about it. The problem is, however, that fundamental realism  seems inextricably linked to endorsing an ontology once one moves away from a final theory claim. Given that the fundamental realist only asserts the theory's approximate truth, it is the endorsed ontology
that provides the basis for understanding what makes the theory approximately true even if its empirical predictions are not fully accurate.

It was our very starting point, however, to detach ontology from realism. Therefore, aiming for fundamental realism in the absence of a final theory claim is a non-starter if based on our general account of scientific realism in the face of dualities.

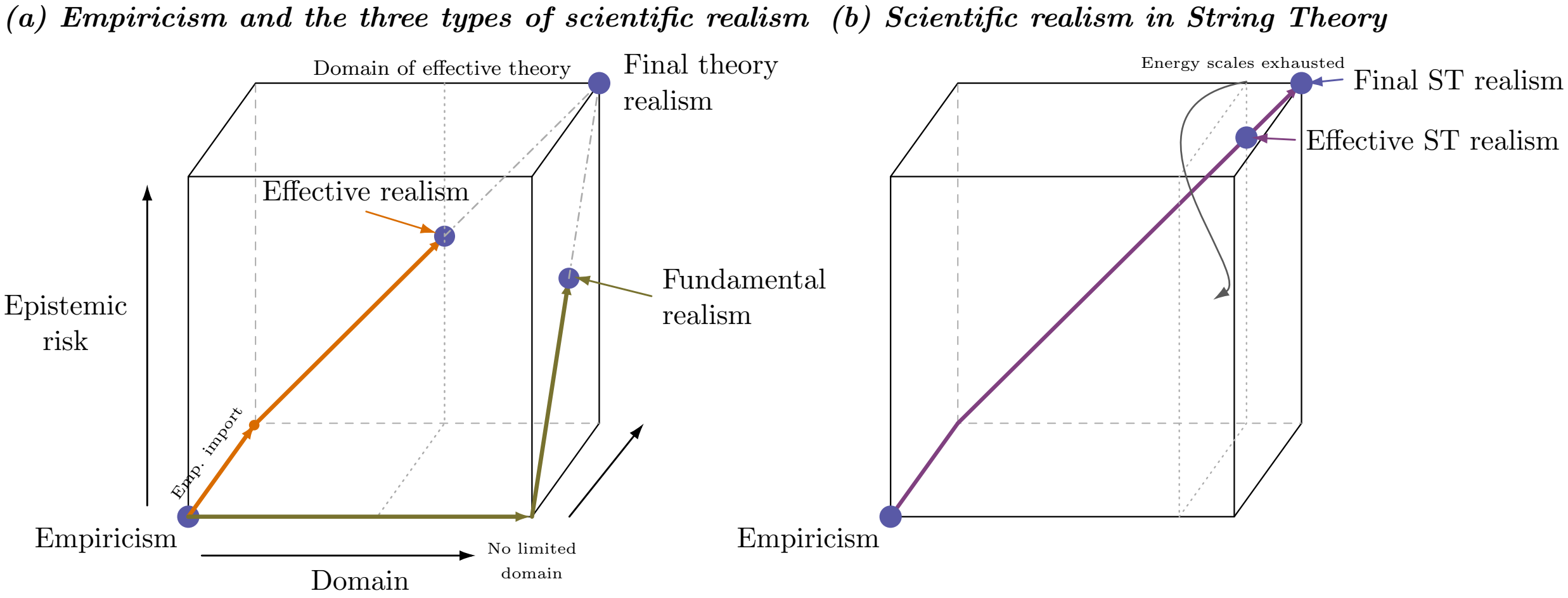
\begin{figure}[ht!]
\centering

\resizebox{\linewidth}{!}{%
\begin{tikzpicture}[
    line cap=round,
    line join=round,
    >={Latex[length=2.2mm,width=1.4mm]},
    lab/.style={font=\small},
    sml/.style={font=\scriptsize},
    point/.style={circle,fill=black,inner sep=1.6pt},
    guide/.style={gray!70,dashed,line width=.45pt},
    cube/.style={black,line width=.55pt},
    stline/.style={violet!50!gray,line width=1.5pt},
    stpoint/.style={
        circle,
        fill=blue!45!gray,
        inner sep=1.8pt
    }
]


\begin{scope}


\coordinate (A)  at (0,0);
\coordinate (B)  at (4.6,0);

\coordinate (C)  at (0.9,1.25);
\coordinate (D)  at (5.5,1.25);

\coordinate (At) at (0,4.55);
\coordinate (Bt) at (4.6,4.55);
\coordinate (Ct) at (0.9,5.80);
\coordinate (Dt) at (5.5,5.80);


\node[
    font=\small\bfseries,
    align=center
]
at (3.0,6.65)
{
    \textit{(a) Empiricism and the three types of scientific realism}
};


\draw[cube]
    (A)--(B)--(D);

\draw[cube]
    (A)--(At)--(Bt)--(Dt)--(D);

\draw[cube]
    (At)--(Ct)--(Dt);

\draw[cube]
    (B)--(Bt);

\draw[guide]
    (A)--(C)--(D);

\draw[guide]
    (C)--(Ct);


\draw[
    ->,
    line width=.7pt
]
    (-0.55,0.15)
    --
    (-0.55,4.45);

\node[
    lab,
    align=center,
    anchor=east
]
at (-0.67,2.60)
{
    Epistemic\\
    risk
};


\draw[
    ->,
    line width=.7pt
]
    (0.18,-0.52)
    --
    (3.85,-0.52);

\node[
    lab,
    anchor=north
]
at (2.30,-0.57)
{
    Domain
};


\draw[
    ->,
    orange!85!black,
    line width=1.1pt
]
(A) -- (C)
node[
    pos=0.55,
    sloped,
    above=1pt,
    sml,
    text=black
]
{
    \tiny Emp. import
};

\draw[
    ->,
    line width=.7pt
]
    (5.1,0.0)
    --
    (6.1,1.25);
node[
    pos=6.55,
    sloped,
    above=1pt,
    sml,
    text=black
]
{
    \tiny Emp. import
};


\node[
    circle,
    fill=blue!30!gray,
    inner sep=3pt
]
at (A) {};

\node[
    lab,
    anchor=north east
]
at (A)
{
    Empiricism
};

\node[
    sml,
    align=center,
    anchor=north
]
at ($(B)+(0,-0.2)$)
{
    \tiny No limited\\
    \tiny domain
};


\coordinate (Ebase)
    at ($(A)!0.98!(C)$);

\coordinate (ErearBase)
    at ($(C)!0.55!(D)$);

\coordinate (ErearTop)
    at ($(Ct)!0.55!(Dt)$);

\coordinate (EfrontBase)
    at ($(A)!0.55!(B)$);

\coordinate (EDomainAxis)
    at ($(0.18,0.0)!0.55!(4.35,0.0)$);

\coordinate (Etop)
    at ($(ErearBase)!0.55!(ErearTop)$);

\draw[
    orange!85!black,
    line width=1.6pt
]
    (A)--(Ebase);

\draw[
    ->,
    orange!85!black,
    line width=1.6pt
]
    (Ebase)--(Etop);

\fill[
    orange!85!black
]
    (Ebase) circle (2pt);

\fill[
    blue!30!gray
]
    (Etop) circle (4pt);

\node[
    lab,
    anchor=south
]
    (EffLab)
    at ($(Etop)+(-1.05,0.33)$)
{
    Effective realism
};

\draw[
    ->,
    orange!85!black,
    line width=.65pt
]
    (EffLab.south)
    --
    ($(Etop)+(-0.1,0.04)$);

\draw[
    gray!65,
    dotted,
    line width=.6pt
]
    (EDomainAxis)
    --
    (EfrontBase)
    --
    (ErearBase)
    --
    (Etop)
    --
    (ErearTop);
    \draw[
    gray!65,
    dash dot,
    line width=.65pt
]
    (Etop) -- (Dt);


\coordinate (Fend)
    at ($(B)!0.55!(Dt)+(0,0)$);

\draw[
    ->,
    olive!70!black,
    line width=1.6pt
]
    (A)--(B);

\draw[
    ->,
    olive!70!black,
    line width=1.6pt
]
    (B)--(Fend);

\fill[
    blue!30!gray
]
    (Fend) circle (4pt);

\node[
    lab,
    align=left,
    anchor=west
]
    (FundLab)
at (6.20,2.95)
{
    Fundamental\\
    realism
};

\draw[
    ->,
    olive!70!black,
    line width=.7pt
]
    (FundLab.west)
    --
    ($(Fend)+(0.06,0.02)$);
    \draw[
    gray!65,
    dash dot,
    line width=.65pt
]
(Fend) -- (Dt);


\node[
    point,
    fill=blue!30!gray,
    inner sep=3pt
]
    at (Dt) {};

\node[
    lab,
    align=left,
    anchor=west
]
at ($(Dt)+(0.18,0.02)$)
{
    Final theory\\
    realism
};


\node[
    sml,
    align=center
]
at (3.45,5.98)
{
    Domain of effective theory
};

\end{scope}


\begin{scope}[xshift=9.4cm]


\coordinate (A2)  at (0,0);
\coordinate (B2)  at (4.6,0);

\coordinate (C2)  at (0.9,1.25);
\coordinate (D2)  at (5.5,1.25);

\coordinate (At2) at (0,4.55);
\coordinate (Bt2) at (4.6,4.55);
\coordinate (Ct2) at (0.9,5.80);
\coordinate (Dt2) at (5.5,5.80);


\node[
    font=\small\bfseries,
    align=center
]
at (3.0,6.65)
{
    \textit{(b) Scientific realism in String Theory}
};


\draw[cube]
    (A2)--(B2)--(D2);

\draw[cube]
    (A2)--(At2)--(Bt2)--(Dt2)--(D2);

\draw[cube]
    (At2)--(Ct2)--(Dt2);

\draw[cube]
    (B2)--(Bt2);

\draw[guide]
    (A2)--(C2)--(D2);

\draw[guide]
    (C2)--(Ct2);


\coordinate (STbase)
    at (C2);

\draw[
    stline
]
    (A2)--(STbase);

\draw[
    ->,
    stline
]
    (STbase)--(Dt2);


\def\xplane{0.84}

\coordinate (P1)
    at ($(A2)!\xplane!(B2)$);

\coordinate (P2)
    at ($(C2)!\xplane!(D2)$);

\coordinate (P3)
    at ($(Ct2)!\xplane!(Dt2)$);

\coordinate (P4)
    at ($(At2)!\xplane!(Bt2)$);

\draw[
    gray!65,
    dotted,
    line width=.55pt
]
    (P1)--(P2)--(P3)--(P4)--cycle;


\coordinate (EffST)
    at ($(C2)!\xplane!(Dt2)$);

\node[
    stpoint,
    fill=blue!30!gray,
    inner sep=3pt
]
    at (EffST) {};

\node[
    lab,
    anchor=west
]
    (EffSTLab)
    at ($(EffST)+(0.65,-0.03)$)
{
    Effective ST realism
};

\draw[
    ->,
    violet!50!gray,
    line width=.7pt
]
    (EffSTLab.west)
    --
    ($(EffST)+(0.06,0)$);


\coordinate (FinalST)
    at (Dt2);

\node[
    stpoint,
    fill=blue!30!gray,
    inner sep=3pt
]
    at (FinalST) {};

\node[
    lab,
    anchor=west
]
    (FinalSTLab)
    at ($(FinalST)+(0.55,0.05)$)
{
    Final ST realism
};

\draw[
    ->,
    blue!30!gray,
    line width=.7pt
]
    (FinalSTLab.west)
    --
    ($(FinalST)+(0.06,0)$);


\node[
    circle,
    fill=blue!30!gray,
    inner sep=3pt
]
    at (A2) {};

\node[
    lab,
    anchor=north east
]
    at (A2)
{
    Empiricism
};


\node[
    sml,
    align=center,
    anchor=south
]
    (Energy)
    at ($(P3)+(0,0.02)$)
{
    \tiny Energy scales exhausted
};

\coordinate (PlaneMid) at ($(P1)!0.5!(P3)$);

\draw[
    ->,
    black!65,
    line width=.65pt
]
    (Energy.south)
    .. controls ($(Energy.south west)+(-0.45,-0.35)$) and ($(PlaneMid)+(0.55,0.35)$) ..
    (PlaneMid);

\end{scope}

\end{tikzpicture}%
}

\caption{\footnotesize
Panel (a) schematically represents the different forms of realist commitment in terms of the epistemic risk they involve. 
Epistemic risk can be increased in two orthogonal directions, by increasing the domain of universal claims on the theory's status, and by increasing the "empirical import" of such claims.   
Empiricism refrains from endorsing any universal claim about the status of a theory and therefore makes no universal claims on the theory's status. Fundamental realism has limited empirical import (because it allows for approximate truth), but has no limited domain. Effective realism claims full empirical adequacy (thereby maximizing empirical import), but only within a specified domain.  Final theory realism combines maximal commitment in both dimensions: it claims full empirical adequacy without limiting the domain, thereby representing maximal epistemic risk. Panel (b) represents an application of the same framework to string theory, showing  empiricism, effective string theory realism, and final theory realism for string theory. Note that fundamental realism for non-final string theory is absent because of the separation of string ontology from realist commitment.
}

\label{fig:realism-cube}

\end{figure}

Which leaves us with effective realism. 
But this suggestion looks a bit awkward as well. One cannot simply assert that string theory is effective in the same sense as the Standard Model unless one can identify what makes it effective\footnote{In Figure~\ref{fig:realism-cube}.b, the dotted plane schematically represents the locus at which the energy-scale is exhausted. The effective string theory position is located on this plane.}. This is where the analogy with EFT becomes strained. In the cases discussed above, effective realism is adequate because the theory has a determinate domain of applicability and a clear manner of locating a possible breakdown, typically through energy-scale decoupling, renormalization-group flow, or the appearance of new degrees of freedom \cite{Georgi:1993mps, Burgess_2007}.  The viability of the theory can therefore be located, and its future stability can be meaningfully assessed. 

String theory presents a rather different situation. Once the final theory claim is abandoned, one is immediately confronted with the question on what grounds its empirical viability and how the boundaries of that viability are to be identified. Unlike ordinary effective theories, string theory does not come equipped with an externally specified regime beyond which its predictions cease to be valid. Nor is there a generally accepted successor theory relative to which string theory could be understood as an approximate framework. The difficulty is therefore not merely philosophical. Rather, it reflects an unresolved physical issue that arises once string theory is not viewed as a final theory. 

From this perspective, the challenge facing effective realism is inseparable from a challenge facing string theory itself. Effective realism requires a domain whose stability can be projected into the future. Yet in the case of string theory, the identification of such a domain remains unclear. The issue is therefore not simply whether one can formulate a realist attitude toward string theory. Before asking what it means to be a realist about string theory, one must first ask in what sense string theory can be regarded as a viable theory whose limits of applicability can be meaningfully specified.

This diagnosis allows a more precise answer to the central classificatory question along the epistemic risk scale. In the absence of a final theory claim, the appropriate risk level for string theory is not maximal but rather upper-intermediate. Minimal risk belongs to empiricism, which refutes the forward projection altogether. Maximal risk is attributed to final theory realism, which entails universal and unsurpassable adequacy. Between them lies effective realism. Yet, within that middle category, one should distinguish ordinary EFT cases from string theory. As long as effective theories can be characterized by their characteristic energy scales and physics at higher energies can be understood to decouple from low energy phenomenology due to renormalization group reasoning, the epistemic risk associated with effective realism can be spelled out in a straightforward way. Once, as is the case in string theory, no perspective towards a more fundamental theory can be framed in terms of parameters provided by the known theory, effective realism becomes rather difficult to spell out.

If a genuine domain of viability for string theory can be identified, string theory could be understood as effective in a different sense than in an ordinary EFT. No idea of this kind has been developed so far. The research program that may come closest to suggesting perspectives for a development of this kind is based on the entropic gravity approach proposed in \cite{Verlinde2010}.
If future developments provide a more concrete understanding of a possible path towards more fundamental physical descriptions beyond string theory and M-theory, this would turn effective realism about string theory into a more concrete position. As it stands, it rather serves as a way of characterizing the epistemic status of possible future research trajectories if they materialize.


\section{Conclusion}

\label{conclusion}

The paper develops a coherent concept of realist commitment that can account for the issues that arise in the context of effective realism as well as for those faced in the context of string theory. 

The basic idea is to understand realist commitment primarily as taking an epistemic risk by endorsing universal statements about a theory's epistemic status that would be rejected by the empiricist. Those statements can be hedged in various ways, thereby providing the basis for various types of scientific realism. 

The emphasis on epistemic risk provides a basis for explaining why effective realism merits being called realism despite refraining from asserting any import the effective theory has on the ontic characteristics of the fundamental theory. At the same time, it can explain how scientific realism can be upheld once it is separated from ontology in light of string dualities.

Moreover, the view we propose provides a systematic account of forms of realist commitment in the context of advanced physics.
The distinction between  fundamental and effective realism is understood in terms of different ways of hedging the universal claims that carry realist commitment.

Fundamental realism asserts the approximate truth of specified forms of statements, such as statements about the theory's ontology or its structure. The asserted approximate truth is consistent with deviations of empirical data from the theories' predictions.

Effective realism, to the contrary, asserts the full empirical viability of the theory in an effective domain. Effective realism therefore is not dependent on (though in general compatible with) the endorsement of a certain ontology. Thus, it paves the way for a separation of realism from ontology in the context of string theory. 

Decoupling realism from ontology, on this view, does not weaken scientific realism, but rather forces a shift in what realist commitment is taken to consist in. This shift is in tune with what is suggested from an effective realist perspective as well.

One can remove all limitations to realist commitment if one endorses a final theory claim about a theory. This amounts to asserting the full empirical viability of the theory, thereby removing the constraints on the empirical domain that is found in effective realism. It also amounts to striking out the term \enquote{approximate} from fundamental realism. In principle, final theory realism could include asserting a true ontology. In the context of string theory, however, we suggest that the separation of ontology from realist commitment blocks that step.

Final theory realism is not the only form of realism, however, that is consistent with string theory. If a more fundamental theory than string theory contains some parameter that allows one to carve out a domain of empirical viability of string theory, that could provide a basis for some form of effective realism about string theory.

\appendix

\vspace{2cm}

\section*{Acknowledgements}
We are grateful to Gui Franzmann for very helpful discussions. This research was in part funded by the Swedish Research Council grant number  2022-01893\_VR (Richard Dawid) and by the John Templeton Foundation Grant ID:63670 (Richard Dawid and Roukaya Dekhil).

\vspace{2cm}

\bibliography{biblio}
\bibliographystyle{plainnat}
\end{document}